\documentclass[aps,prb,reprint,superscriptaddress,longbibliography,floatfix]{revtex4-2}

\usepackage{amsmath,amssymb}
\usepackage{graphicx}
\usepackage[
  colorlinks=true,
  linkcolor=blue,
  urlcolor=blue,
  citecolor=blue,
  pdftitle={Quantifying the proximity of TmZn2GaO5 to an emergent U(1) quantum critical point},
]{hyperref}

\ifdefined\XeTeXversion
    \usepackage{bookmark}
\fi

\newcommand{\tzgo}{TmZn\textsubscript{2}GaO\textsubscript{5}}
\newcommand{\tmgo}{TmMgGaO\textsubscript{4}}

\begin{document}

\title{Quantifying the proximity of \texorpdfstring{\tzgo{}}{TmZn2GaO5} to an emergent \texorpdfstring{$U(1)$}{U(1)} quantum critical point}

\author{Yu Zhang}
\affiliation{Lanzhou Center for Theoretical Physics, Lanzhou University, Lanzhou 730000, China}
\affiliation{Key Laboratory of Quantum Theory and Applications of MoE, Lanzhou University, Lanzhou 730000, China}
\affiliation{Key Laboratory of Theoretical Physics of Gansu Province and Gansu Provincial Research Center for Basic Disciplines of Quantum Physics, Lanzhou University, Lanzhou 730000, China}

\author{Yang Liu}
\affiliation{Lanzhou Center for Theoretical Physics, Lanzhou University, Lanzhou 730000, China}
\affiliation{Key Laboratory of Quantum Theory and Applications of MoE, Lanzhou University, Lanzhou 730000, China}
\affiliation{Key Laboratory of Theoretical Physics of Gansu Province and Gansu Provincial Research Center for Basic Disciplines of Quantum Physics, Lanzhou University, Lanzhou 730000, China}

\author{Guowen Jiang}
\affiliation{Lanzhou Center for Theoretical Physics, Lanzhou University, Lanzhou 730000, China}
\affiliation{Key Laboratory of Quantum Theory and Applications of MoE, Lanzhou University, Lanzhou 730000, China}
\affiliation{Key Laboratory of Theoretical Physics of Gansu Province and Gansu Provincial Research Center for Basic Disciplines of Quantum Physics, Lanzhou University, Lanzhou 730000, China}

\author{Jize Zhao}
\email{zhaojz@lzu.edu.cn}
\affiliation{Lanzhou Center for Theoretical Physics, Lanzhou University, Lanzhou 730000, China}
\affiliation{Key Laboratory of Quantum Theory and Applications of MoE, Lanzhou University, Lanzhou 730000, China}
\affiliation{Key Laboratory of Theoretical Physics of Gansu Province and Gansu Provincial Research Center for Basic Disciplines of Quantum Physics, Lanzhou University, Lanzhou 730000, China}

\begin{abstract}
The triangular-lattice magnet \tzgo{} is close to an ideal realization of the transverse-field Ising model, with an intrinsic transverse field $\Delta$, a
nearest-neighbor exchange $J_1$, and a weak next-nearest-neighbor exchange $J_2$. However, whether its ground state is polarized or three-sublattice
ordered remains under debate. Here we compute the ground-state phase diagram of the $J_1$--$J_2$ transverse-field Ising model with a tensor-network method.
Quantum fluctuations considerably enlarge the polarized region relative to mean-field theory, and a nested three-sublattice phase appears where
antiferromagnetic $J_2$ dominates. The parameters of \tzgo{} are determined by comparing tensor-network and quantum Monte Carlo results with
neutron-scattering and thermodynamic data. We find $\Delta=0.824$~meV, $J_1/\Delta=1.1$, and $J_2/\Delta=0.04$. Compared with the linear spin-wave
estimate, $J_1/\Delta$ is nearly twice as large and $J_2$ changes sign from ferromagnetic to antiferromagnetic. These parameters place the material in the
polarized phase, close to the three-dimensional XY transition to the three-sublattice phase, at which a $U(1)$ symmetry emerges. The thermodynamic
data are relatively insensitive to $J_2$, which is constrained mainly by the relative excitation energies at the $K$ and $M$ points. As the transition is
approached, the excitation at $K$ softens and the low-energy spectral weight concentrates around $K$; at the fitted parameters the calculated gap at $K$ is $0.24$~meV, about $0.3\Delta$.
These results make \tzgo{} a quantitatively characterized platform for emergent $U(1)$ critical dynamics, and show that
its strong low-energy weight at $K$ reflects critical correlations rather than static three-sublattice order.
\end{abstract}

\maketitle
\ifdefined\XeTeXversion\bookmarksetup{startatroot}\fi

\section{Introduction}

Frustrated Ising magnets in a transverse field are among the simplest systems in which geometric frustration and quantum fluctuations act 
together~\cite{Moessner2000Two-DimensionalPeriodic,Moessner2001IsingModels}. On the triangular lattice, an antiferromagnetic nearest-neighbor exchange
$J_1$ cannot be satisfied on all three bonds of a triangle. The classical model has a macroscopically degenerate set of ground states and exhibits no long-range
order~\cite{Wannier1950AntiferromagnetismThe}, a state known as the classical spin liquid. The transverse field therefore plays a double role. A weak field induces
tunneling within the degenerate manifold and selects a three-sublattice~(3SL) ordered state through an order-by-disorder mechanism, whereas a strong field polarizes
the spins and destroys this order~\cite{Moessner2000Two-DimensionalPeriodic,Isakov2003InterplayOf,Powalski2013DisorderBy,Wang2017CautionOn,Fey2019QuantumCriticality}.
This is in contrast to the unfrustrated transverse-field Ising model (TFIM), in which the exchange alone already orders the system and the field only competes
with it~\cite{Pfeuty1970TheOne-Dimensional,Sachdev2011QuantumPhase}. In real materials, $J_1$ is in general accompanied by a next-nearest-neighbor
exchange $J_2$, which, when antiferromagnetic, competes with the 3SL order and favors a stripe state~\cite{Li2020Kosterlitz-ThoulessMelting}.
In the following, we refer to the model with both couplings as the $J_1$--$J_2$ TFIM and reserve the term nearest-neighbor TFIM for the limit $J_2=0$.

Clean realizations of the TFIM in magnetic materials are scarce, because the exchange is seldom purely of Ising form and the transverse field usually has to be applied
externally~\cite{Churchill2024TransformingFrom,Bitko1996QuantumCritical,Kinross2014EvolutionOf}.
Triangular-lattice compounds of the non-Kramers ion Tm$^{3+}$ supply both ingredients intrinsically. The crystal field leaves two closely spaced singlets as the low-energy states, 
which together form a pseudospin-1/2. Only the pseudospin component along the crystallographic $c$ axis carries a dipole moment, so that the exchange
is predominantly of Ising form, while the splitting between the two singlets acts as a transverse field that is present without any applied field~\cite{Liu2020IntrinsicQuantum}.
The resulting Hamiltonian is the $J_1$--$J_2$ TFIM. This description was first established for \tmgo{}~\cite{Shen2019IntertwinedDipolar}, which orders in a 3SL structure at 
low temperatures and whose order has been proposed to melt through two successive Berezinskii--Kosterlitz--Thouless transitions upon heating~\cite{Li2020Kosterlitz-ThoulessMelting,Hu2020EvidenceOf}.
In that compound, however, Mg and Ga share a crystallographic site, which introduces disorder into the environment of the Tm ions~\cite{Li2020PartialUp-Up-Down}. In the recently synthesized \tzgo{}, 
Zn and Ga occupy distinct crystallographic sites, substantially reducing site mixing~\cite{Ennis2026CloseProximity,Zhang2025EvidenceFor}. In addition, $|J_2|$ amounts to only a few percent of $J_1$ 
in both the earlier analysis~\cite{Ennis2026CloseProximity} and the present work. \tzgo{} is therefore close to an ideal realization of the nearest-neighbor triangular-lattice TFIM.

However, where \tzgo{} sits in the phase diagram remains unsettled. Ennis \textit{et al.}~\cite{Ennis2026CloseProximity} found no magnetic order down to 50~mK and a gapped excitation at the $K$ point, 
and placed the material in the polarized phase, close to its boundary with the 3SL phase. Zhang \textit{et al.}~\cite{Zhang2025EvidenceFor}, in contrast, have suggested that it develops 
3SL order and lies very close to criticality. The earlier parameter estimates for \tzgo{} rest on mean-field theory and linear spin-wave theory (LSWT), 
which are least reliable precisely where they are needed here, namely in the vicinity of a quantum critical point~(Appendix~\ref{app:lswt}).
\tmgo{} illustrates the problem as well. As we show below, the parameters obtained for it from an LSWT fit of the dispersion~\cite{Shen2019IntertwinedDipolar} fall inside the polarized phase once quantum fluctuations are taken into account, although the material orders. Determining the exchange parameters of \tzgo{} and locating it in the phase diagram therefore requires a treatment of the ground state, thermodynamic properties, and excitation spectrum beyond semiclassical approximations.

In this work, we compute the ground-state phase diagram of the $J_1$--$J_2$ TFIM with infinite projected entangled-pair states (iPEPS)~\cite{Verstraete2004RenormalizationAlgorithms,Jordan2008ClassicalSimulation,Corboz2016VariationalOptimization,Liao2019DifferentiableProgramming}, a tensor-network method for two-dimensional systems whose accuracy can be improved systematically, and we determine the microscopic parameters of \tzgo{} by comparing the dynamical spin structure factor from iPEPS with inelastic neutron scattering data and the specific heat and magnetization from quantum Monte Carlo (QMC) simulations~\cite{Sandvik1991QuantumMonte,Sandvik2003StochasticSeries} with thermodynamic measurements. Quantum fluctuations enlarge the polarized region considerably relative to the mean-field phase diagram, and a nested 3SL phase appears where antiferromagnetic $J_2$ dominates. We find that \tzgo{} lies on the polarized side of the transition and close to it, with $J_1$ substantially larger than the LSWT estimate. Although $J_2$ has little effect on the specific heat, it controls the relative excitation energies at the $K$ and $M$ points and cannot be dropped in a description of the measured dispersion. Finally, we show that the excitation at $K$ softens and the low-energy spectral weight concentrates around $K$ well before the transition is reached, so that the strong low-energy response observed at $K$ does not by itself imply static 3SL order.

The rest of the paper is organized as follows. In Sec.~\ref{sec:model}, we introduce the model and the numerical methods. The ground-state phase diagram is presented in Sec.~\ref{sec:phase_diagram}. In Sec.~\ref{sec:dynamics}, we determine the parameters of \tzgo{} and discuss the evolution of the spin dynamics on approaching the quantum phase transition. We summarize our conclusions in Sec.~\ref{sec:conclusion}.

\section{Model and methods}
\label{sec:model}

The Hamiltonian of the spin-$1/2$ $J_1$--$J_2$ TFIM on the triangular
lattice~\cite{Liao2021PhaseDiagram,Ennis2026CloseProximity} can be written as
\begin{equation}
	\mathcal{H} = J_1\sum_{\langle ij\rangle} S_i^z S_j^z
	+ J_2\sum_{\langle\!\langle ij\rangle\!\rangle} S_i^z S_j^z
	+ \sum_i \left(\Delta S_i^y - h_z S_i^z\right),
	\label{eq:model}
\end{equation}
where the first two sums run over nearest- and next-nearest-neighbor bonds, and $\Delta$ and $h_z$ are the transverse and longitudinal fields, respectively. For \tzgo{}, $h_z=g_c\mu_B B_c$, where
$B_c=\mu_0 H$ is the magnetic field applied along the crystallographic $c$ axis, $\mu_B$ is the Bohr magneton, and
$g_c$ is the longitudinal effective $g$ factor. Previous studies have shown that the 3SL order melts through two successive Berezinskii--Kosterlitz--Thouless transitions upon heating~\cite{Isakov2003InterplayOf,Li2020Kosterlitz-ThoulessMelting}. When spatial anisotropy is introduced into the nearest-neighbor exchange, an incommensurate phase emerges between the three-sublattice and stripe phases~\cite{Zhou2022QuantumDynamics,Zhou2023QuantumTricriticality}. In this work, we focus on the spatially isotropic model and calculate the ground-state phase diagram and excitation spectra at zero longitudinal field ($h_z=0$); 
the magnetization fits in Sec.~\ref{sec:dynamics} use $h_z\neq0$.

\begin{figure}[!b]
    \centering
    \includegraphics[width=0.99\columnwidth]{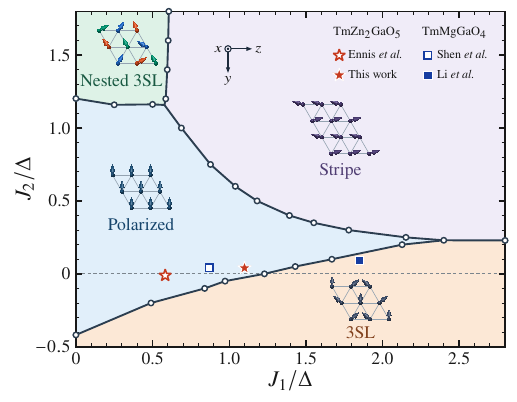}
    \caption{Ground-state phase diagram of the $J_1$--$J_2$ TFIM obtained with iPEPS at bond dimensions up to $D=4$. Open circles mark the transition points. 3SL and Nested 3SL denote the conventional and nested three-sublattice phases, respectively. The schematic spin insets show local expectations in the $y$--$z$ plane using the spin axes shown at the top (horizontal $\langle S^z\rangle$, vertical $-\langle S^y\rangle$). Material parameters are shown for \tzgo{} from Ennis \textit{et al.}~\cite{Ennis2026CloseProximity} (open red star) and this work (filled red star), and for \tmgo{} from Shen \textit{et al.}~\cite{Shen2019IntertwinedDipolar} (open blue square) and Li \textit{et al.}~\cite{Li2020Kosterlitz-ThoulessMelting} (filled blue square).}
    \label{fig:1}
\end{figure}

For the phase diagram and the excitation spectra, we first determine the ground state variationally using infinite projected entangled-pair states
(iPEPS)~\cite{Jordan2008ClassicalSimulation,Corboz2016VariationalOptimization}. We optimize the tensors using automatic differentiation~\cite{Liao2019DifferentiableProgramming}
and evaluate the expectation values of physical observables using the corner transfer matrix renormalization group (CTMRG) method~\cite{Nishino1996CornerTransfer,Orus2009SimulationOf}.
We calculate the excitation energies and the longitudinal dynamical spin structure factor
$S^{zz}(\mathbf{q},\omega)$ using the iPEPS excitation ansatz~\cite{Vanderstraeten2015ExcitationsAnd,Ponsioen2022AutomaticDifferentiation,Ponsioen2023ImprovedSummations,Ponsioen2020ExcitationsWith,Xu2025SimulatingSpin,Chi2022SpinExcitation}.

In addition to the excitation spectrum, we calculate the thermodynamic properties of the model and compare the results with experiment~\cite{Ennis2026CloseProximity,Zhang2025EvidenceFor}. 
We use finite-temperature quantum Monte Carlo simulations based on the stochastic series expansion~\cite{Sandvik1991QuantumMonte,Sandvik2003StochasticSeries} to obtain the magnetic specific 
heat and the $c$-axis magnetization.
Our QMC implementation is based on the open-source code \texttt{QMC\_LTFIM}~\footnote{\url{https://github.com/PIQuIL/QMC_LTFIM}}.
For given values of $J_1/\Delta$ and $J_2/\Delta$, we set the overall energy scale by fitting the temperature dependence of the zero-field $C_m/T$.
With this scale fixed, the field dependence of the $c$-axis magnetization gives the effective $g$ factor that relates the pseudospin polarization to the measured Tm moment.

\section{Ground-state phase diagram}
\label{sec:phase_diagram}

Figure~\ref{fig:1} shows the ground-state phase diagram of the $J_1$--$J_2$ TFIM obtained with iPEPS. As in the mean-field phase diagram of Ref.~\cite{Ennis2026CloseProximity}, we find a polarized phase, 
a 3SL phase, and a stripe phase. Quantum fluctuations, however, considerably enlarge the polarized region. In addition, a nested 3SL phase appears in the regime 
where antiferromagnetic $J_2$ dominates.

At $J_2=0$, the spins are nearly independent and polarized along the negative $y$ axis when $\Delta\gg J_1$. In the opposite limit, quantum fluctuations induced by the transverse field lift the macroscopic degeneracy arising from geometric frustration and select a three-sublattice state with sixfold clock order~\cite{Moessner2000Two-DimensionalPeriodic,Isakov2003InterplayOf}. With increasing $J_1/\Delta$, the system undergoes a continuous transition from the polarized phase to the 3SL phase in the three-dimensional XY universality class~\cite{Powalski2013DisorderBy,Wang2017CautionOn,Fey2019QuantumCriticality}. Our iPEPS results are in excellent agreement with those of previous QMC studies~\cite{Isakov2003InterplayOf,Wang2017CautionOn}. These studies show that the sixfold clock anisotropy is irrelevant at criticality, giving rise to an emergent $U(1)$ symmetry of the 3SL order parameter.
Introducing a ferromagnetic next-nearest-neighbor coupling ($J_2<0$) reinforces intra-sublattice alignment and lowers the critical $J_1/\Delta$ for 3SL order. An antiferromagnetic $J_2$ competes with the 3SL order and favors stripe order~\cite{Li2020Kosterlitz-ThoulessMelting,Zhou2023QuantumTricriticality}. In the stripe phase, the $z$ component of the spin is uniform along each row and alternates in sign from row to row. As shown in Fig.~\ref{fig:1}, the polarized region separating the two ordered phases gradually narrows and eventually disappears with increasing $J_1/\Delta$.

\begin{figure}[!t]
    \centering
    \includegraphics[width=\columnwidth]{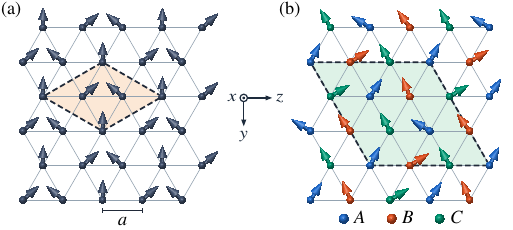}
    \caption{Spin configurations obtained with iPEPS in (a) the 3SL phase at $(J_1/\Delta,J_2/\Delta)=(1.6,0)$ and (b) the nested 3SL phase at $(0.4,1.6)$.
        The central triad indicates the spin-component axes, with arrows showing local expectations $(\langle S_i^z\rangle,\langle S_i^y\rangle)$ in the $y$--$z$ plane.
        The dashed rhombi outline the magnetic unit cells, with side lengths $\sqrt{3}a$ in (a) and $3a$ in (b). The colors in (b) distinguish the three triangular lattices $A$, $B$, and $C$.}
    \label{fig:2}
\end{figure}

The behavior in the antiferromagnetic $J_2$-dominated regime is similar to that in the $J_1$-dominated regime. At $J_1=0$, the triangular lattice decomposes into three independent triangular lattices of spacing $\sqrt{3}a$, with $a$ the nearest-neighbor distance of the original lattice. Since $J_2$ acts as a nearest-neighbor exchange on each enlarged lattice, increasing $J_2/\Delta$ drives three simultaneous but independent XY transitions. At this decoupled critical point, each of the three order parameters has its own emergent $U(1)$ symmetry. A finite $J_1$ couples the three lattices. On each of
the other two lattices, the three nearest neighbors of
a given site form an elementary triangle. Their contributions
to the longitudinal exchange field cancel to first order
in $J_1$ if the three longitudinal spin components sum to
zero. Our iPEPS calculations show that each lattice retains
its 3SL order over a finite range of $J_1/\Delta$,
giving rise to the nested 3SL phase. Figure~\ref{fig:2}(a) shows the three-site magnetic unit cell of the 3SL phase.
The magnetic unit cell of the nested phase contains nine sites,
three from each of the enlarged triangular lattices $A$, $B$, and $C$.
In the configuration shown in Fig.~\ref{fig:2}(b),
two spins on each enlarged triangle have longitudinal
components of the same sign, while the third has a
larger longitudinal component of the opposite sign.
The three longitudinal components nearly cancel.
As in the $J_1$-dominated regime, increasing the competing exchange eventually favors stripe order. Whether an incommensurate phase intervenes between the nested 3SL and stripe phases remains an open question.

The nearly horizontal and vertical phase boundaries separating the two three-sublattice phases from the stripe phase can be understood from the competition between the
exchange interactions and the transverse field. For large $J_1/\Delta$, the conventional 3SL and stripe phases have nearly the same nearest-neighbor exchange
energy. Their competition is therefore governed mainly by $J_2/\Delta$. Similarly, for large $J_2/\Delta$, the nested 3SL and stripe phases have nearly the same
next-nearest-neighbor exchange energy, and the phase boundary is determined primarily by $J_1/\Delta$. Appendix~\ref{app:stripe} gives a derivation in the strong-coupling limit.

\begin{figure*}[!t]
    \centering
    \includegraphics[width=\textwidth]{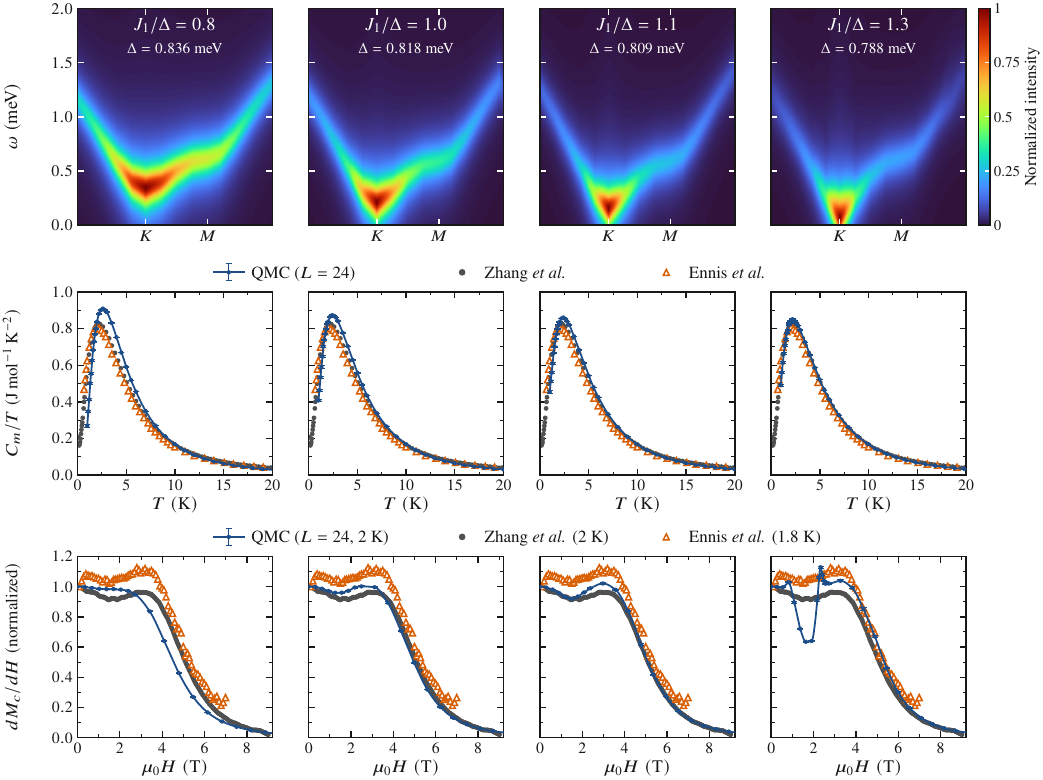}
    \caption{Excitation spectra and thermodynamic properties for increasing $J_1/\Delta$ at $J_2=0$.
        The top row shows the longitudinal dynamical spin structure factor
        $S^{zz}(\mathbf{q},\omega)$ obtained with iPEPS ($D=4$) along $\Gamma$--$K$--$M$--$\Gamma$, with both ends truncated to match the momentum range in Fig.~3(e) of Ref.~\cite{Ennis2026CloseProximity}.
        Each spectrum is broadened with a Lorentzian of half-width $0.15$~meV and normalized to its peak intensity along the full path.
        The $L=24$ QMC results for zero-field $C_m/T$ (middle row) and $dM_c/dH$ at $2$~K (bottom row) are compared with the experimental data digitized from the figures of Zhang \textit{et al.}~\cite{Zhang2025EvidenceFor} and Ennis \textit{et al.}~\cite{Ennis2026CloseProximity}.
        Each $dM_c/dH$ curve is normalized to its lowest-field value.}
    \label{fig:3}
\end{figure*}

\begin{figure*}[!t]
    \centering
    \includegraphics[width=\textwidth]{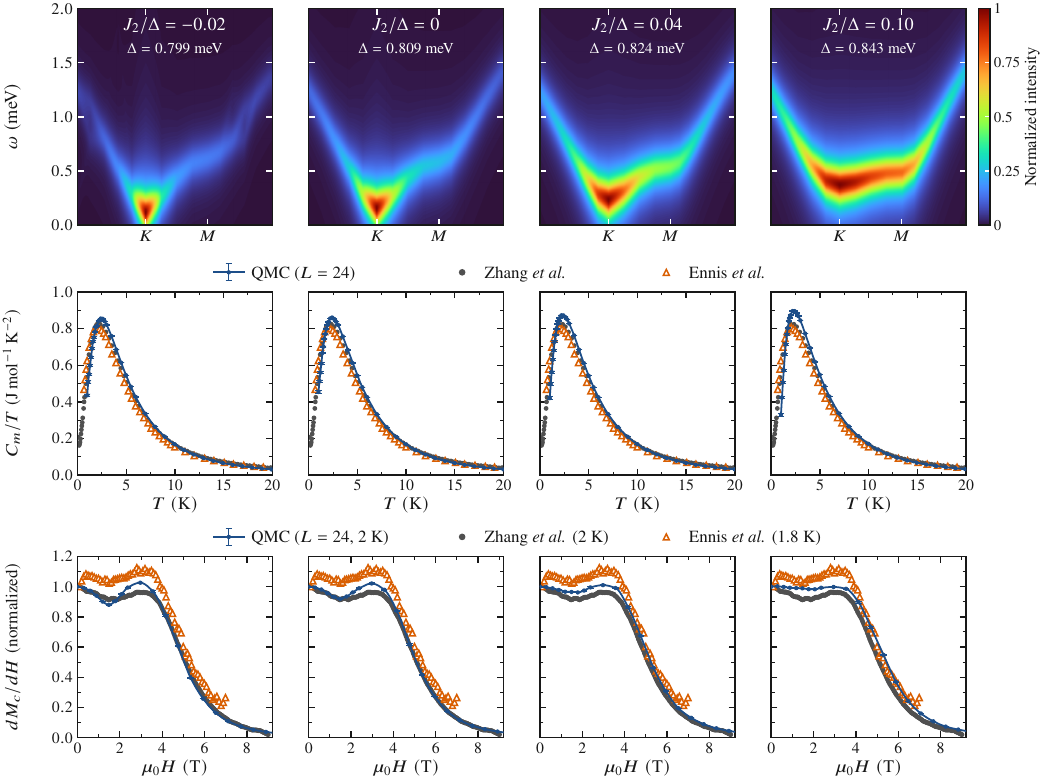}
    \caption{Excitation spectra ($D=4$), zero-field $C_m/T$, and normalized $dM_c/dH$ at fixed $J_1/\Delta=1.1$, with $J_2/\Delta$ increasing from left to right. As in Fig.~\ref{fig:3}, 
	the spectra are shown over the experimental momentum range through $K$ and $M$. The third column corresponds to the fitted parameters of \tzgo{}. All QMC results shown here are for $L=24$.
	The experimental data were digitized from the figures in Refs.~\cite{Ennis2026CloseProximity,Zhang2025EvidenceFor}.}
    \label{fig:4}
\end{figure*}

Although quantum fluctuations substantially shift the phase boundaries, our parameter analysis (Sec.~\ref{sec:dynamics}) still places \tzgo{} in the polarized phase, close to the quantum critical point. For comparison, we also show in Fig.~\ref{fig:1} the parameters of \tmgo{}, which is described by the same model but exhibits 3SL order. We compare the LSWT estimates for \tzgo{}~\cite{Ennis2026CloseProximity} and \tmgo{}~\cite{Shen2019IntertwinedDipolar} with our results and the exponential tensor renormalization group (XTRG) results of Li \textit{et al.}~\cite{Li2020Kosterlitz-ThoulessMelting}, respectively. For both materials, the inclusion of quantum correlations shifts the estimated parameters toward larger values of $J_1/\Delta$ and $J_2/\Delta$. The shift in $J_1/\Delta$ is smaller for \tzgo{}, while the shifts in $J_2/\Delta$ are comparable. Interestingly, for \tzgo{}, the fitted $J_2$ changes sign from ferromagnetic in the LSWT analysis to antiferromagnetic in the present work.

\section{\texorpdfstring{Microscopic parameters and spin dynamics of \NoCaseChange{\tzgo{}}}{Microscopic parameters and spin dynamics of TmZn2GaO5}}
\label{sec:dynamics}

The substantial shifts of the phase boundaries discussed in Sec.~\ref{sec:phase_diagram} highlight the importance of including quantum correlations beyond mean-field theory when determining the microscopic parameters of materials close to a quantum phase transition. For \tzgo{}, previous studies agree that the material lies close to the boundary between the polarized and three-sublattice phases, but place it on opposite sides. Ennis \textit{et al.}~\cite{Ennis2026CloseProximity} observed a gapped excitation at the $K$ point and found no magnetic Bragg peaks at either $K$ or $M$, leading them to conclude that the ground state is polarized. Zhang \textit{et al.}~\cite{Zhang2025EvidenceFor}, on the other hand, observed a weak specific heat anomaly near $0.3$~K under a longitudinal magnetic field and a nonlinearity in the $c$-axis magnetization near $1.5$~T, most clearly seen in $dM_c/dH$. They suggested that \tzgo{} lies just inside the three-sublattice phase, where the ordered moment along the $c$ axis may be too small to be detected by neutron diffraction. In the following, we determine the microscopic parameters of \tzgo{} by fitting both the thermodynamic data and the excitation spectrum, and locate the material in the ground-state phase diagram shown in Fig.~\ref{fig:1}.

We first set $J_2=0$ and consider values of $J_1/\Delta$ on both sides of the quantum critical point. Figure~\ref{fig:3} shows the corresponding excitation spectra and compares the calculated $C_m/T$ and normalized differential susceptibility $dM_c/dH$ with the experimental results of Zhang \textit{et al.}~\cite{Zhang2025EvidenceFor} and Ennis \textit{et al.}~\cite{Ennis2026CloseProximity}. With increasing $J_1/\Delta$, the broad peak in $C_m/T$ shifts to lower temperatures and decreases slightly in height, bringing the calculated curve into better agreement with experiment. Meanwhile, a dip develops in $dM_c/dH$ near $\mu_0H=1.5$~T and becomes increasingly pronounced. The shallow dip observed experimentally is well reproduced at $J_1/\Delta=1.1$. At $J_1/\Delta=1.3$, the calculated $C_m/T$ is in good agreement with experiment, although the dip in $dM_c/dH$ is deeper than observed.

As the system approaches the 3SL phase from the polarized side, the excitation at $K$ softens rapidly and the low-energy spectral weight becomes increasingly concentrated around $K$. At the XY transition, fluctuations of the 3SL order parameter become critical, so the gap is expected to close at the ordering wave vector $K$~\cite{Powalski2013DisorderBy,Fey2019QuantumCriticality}. The excitation energy at $M$, which is not a critical wave vector of the 3SL transition, remains nearly unchanged. At $J_1/\Delta=1.1$, the calculated excitation at $K$ already lies well below the peak in the neutron spectrum reported by Ennis \textit{et al.}~\cite{Ennis2026CloseProximity}. Thus, within the nearest-neighbor TFIM, it is difficult to account for both the thermodynamic and spectroscopic measurements with a single set of parameters.

To illustrate the effect of $J_2$, we show in Fig.~\ref{fig:4} the results for several values of $J_2/\Delta$ at fixed $J_1/\Delta=1.1$. With increasing $J_2/\Delta$, the broad peak in $C_m/T$ changes only slightly. The dip in $dM_c/dH$ becomes progressively shallower and is barely discernible at $J_2/\Delta=0.10$.

The excitation spectrum is considerably more sensitive to $J_2$.
Decreasing $J_2/\Delta$ brings the system closer to the 3SL
phase boundary and leads to the same rapid softening at $K$
as in Fig.~\ref{fig:3}.
With increasing $J_2/\Delta$, the excitation at $K$ hardens,
while that at $M$ softens more gradually.
The ratio $\omega_K/\omega_M$ increases from $0.28$ at $J_2=0$
to $0.45$ at $J_2/\Delta=0.04$ and $0.77$ at $J_2/\Delta=0.10$.
The spectral weight at $M$ also increases relative to that at $K$.

Following the procedure illustrated in Figs.~\ref{fig:3}
and~\ref{fig:4}, we systematically compared the calculated
thermodynamic properties and excitation spectra with experiment
over a range of $J_1/\Delta$ and $J_2/\Delta$.
For \tzgo{}, we estimate
$J_1/\Delta=1.1$ and $J_2/\Delta=0.04$.
At these central values, the thermodynamic data give
$\Delta=0.824$~meV and $g_c=12.81$, corresponding to
$J_1=0.906$~meV and $J_2=0.033$~meV.
While the thermodynamic data are relatively insensitive
to $J_2$, the excitation energies at $K$ and $M$ provide
a more stringent constraint on its value.

For these parameters, the calculated $C_m/T$
reproduces the broad peak observed experimentally, although
the peak is slightly higher and $C_m/T$ decreases more rapidly
at low temperatures. The calculated $dM_c/dH$ exhibits a shallow dip
below $2$~T and a broad maximum near $3$~T, in qualitative
agreement with experiment~\cite{Ennis2026CloseProximity,Zhang2025EvidenceFor}.

For direct comparison with the neutron data of Ennis
\textit{et al.}~\cite{Ennis2026CloseProximity}, we show the
full $K$--$M$ segment and only the measured portions of
$\Gamma$--$K$ and $M$--$\Gamma$ in Figs.~\ref{fig:3}
and~\ref{fig:4}.
At the fitted exchange ratios, the calculated excitation energy
rises from $0.24$~meV at $K$ to $0.55$~meV at $M$.
This increase agrees well with experiment. The calculated energies
lie about $0.06$ and $0.05$~meV below the experimental values
of $0.3$ and $0.6$~meV, respectively.
The calculated spectral weight is concentrated near $K$.
Finite energy resolution and strong quasielastic scattering
at low energies~\cite[Supplemental Material, Fig.~4]{Ennis2026CloseProximity}
complicate a quantitative comparison of the spectral weight
with experiment.

\section{Conclusion}
\label{sec:conclusion}

In this work, we have studied the ground-state phase
diagram and spin dynamics of the triangular-lattice
$J_1$--$J_2$ TFIM using iPEPS and its thermodynamic
properties using QMC simulations. We find that quantum fluctuations
stabilize the polarized phase over a considerably wider
range of exchange interactions than predicted by
mean-field theory. In addition to the polarized,
three-sublattice, and stripe phases, we find a nested
three-sublattice phase in the regime of dominant
antiferromagnetic $J_2$,
where each of the three interpenetrating triangular
lattices develops its own three-sublattice order.

For \tzgo{}, we find that it is difficult to
account for both the thermodynamic and spectroscopic
measurements within the nearest-neighbor TFIM. Although
a weak antiferromagnetic $J_2$ has little effect on the
specific heat, it significantly modifies the excitation
spectrum by raising the excitation energy at $K$ and
lowering it at $M$. By combining the thermodynamic and
spectroscopic results, we estimate $J_1/\Delta=1.1$ and
$J_2/\Delta=0.04$. Compared with the previous LSWT
estimates~\cite{Ennis2026CloseProximity}, $J_1$ is substantially
larger and $J_2$ changes sign from ferromagnetic to
antiferromagnetic.

As the system approaches the three-sublattice phase boundary from the polarized side, the excitation at
$K$ softens rapidly and the low-energy spectral weight
becomes increasingly concentrated around $K$. Our
results suggest that \tzgo{} realizes a polarized
ground state with strong three-sublattice correlations
in the vicinity of a quantum phase transition. This
provides a natural explanation for the strong low-energy
response observed in neutron scattering experiments.
The remaining discrepancies in the low-temperature
specific heat and the excitation energies at $K$ and $M$
suggest that longer-range interactions, including the dipolar couplings, may be relevant.
Further neutron scattering
measurements with improved energy resolution at low
temperatures would be particularly valuable for
determining the excitation gap at $K$ more accurately
and testing this interpretation.

\textit{Note added.} We have recently become aware of a
related QMC study of the finite-temperature phase diagram
of the triangular-lattice $J_1$--$J_2$ TFIM by Otake and
Hotta~\cite{Otake2026FiniteTemperature}. They obtained
good agreement with the measured specific heat of \tzgo{}
for a value of $J_1/\Delta$ close to ours, while keeping
$J_2/J_1$ fixed at the negative value estimated from LSWT.
This further highlights the importance of the excitation
spectrum in determining $J_2$.

\begin{acknowledgments}
We thank Hong-Hao Tu for a helpful discussion.
This work is supported by
the Ministry of Science and Technology of the People's Republic of China (Grant
No.~2022YFA1402704), by the National Natural Science Foundation of China (Grant
Nos.~12274187 and 12247101), by the Fundamental Research Funds for the Central
Universities (Grant No.~\mbox{lzujbky-2025-jdzx07}), and by the Natural Science
Foundation of Gansu Province (Grant Nos.~22JR5RA389 and 25JRRA799).
\end{acknowledgments}

\textit{Data availability.}---The numerical data and analysis scripts used in the present study are publicly available on~\mbox{Zenodo}~\cite{zhang_2026_25757633}.

\appendix

\section{Comparison with linear spin-wave theory}
\label{app:lswt}

\begin{figure}[!t]
    \centering
    \includegraphics[width=\columnwidth]{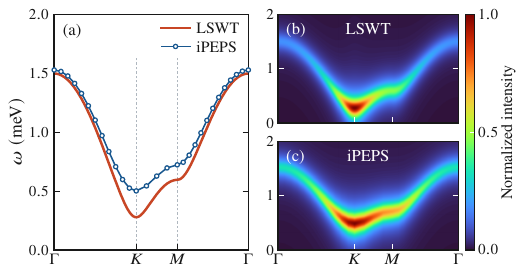}
    \caption{Excitation spectra of \tzgo{} for $J_1=0.53$~meV, $J_2=-0.01$~meV, and $\Delta=0.91$~meV. (a) LSWT dispersion and the iPEPS mode with the largest spectral weight at each momentum.
    (b) LSWT and (c) iPEPS ($D=3$) spectra. Each spectrum is broadened with a Lorentzian of half-width $0.15$~meV and normalized to its maximum intensity along the full path.}
    \label{fig:5}
\end{figure}

For the parameters reported by Ennis \textit{et al.}~\cite{Ennis2026CloseProximity}, Fig.~\ref{fig:5}(a) shows that the iPEPS excitation energy exceeds the LSWT value by only $0.03$~meV at $\Gamma$.
The difference increases to $0.22$~meV at $K$ and $0.13$~meV at $M$. The larger upward shift at $K$ raises $\omega_K/\omega_M$ from $0.47$ in LSWT to $0.69$ in iPEPS.

Figures~\ref{fig:5}(b) and~\ref{fig:5}(c) show that the spectral weight is less concentrated around $K$ in iPEPS than in LSWT, with a higher intensity at $M$ relative to $K$. The iPEPS phase
diagram in Fig.~\ref{fig:1} places this parameter set farther inside the polarized phase than does mean-field theory~\cite{Ennis2026CloseProximity}. We therefore expect weaker three-sublattice correlations and
less enhancement of the spectral weight near~$K$. Both the shifts in the excitation energies and the redistribution of spectral weight highlight the need to go beyond LSWT when
extracting microscopic parameters from the measured excitation spectrum.

\section{Stripe phase boundaries at~strong~coupling}
\label{app:stripe}

In Fig.~\ref{fig:1}, the boundary between the 3SL and
stripe phases is nearly horizontal at large $J_1/\Delta$,
whereas that between the nested 3SL and stripe phases
is nearly vertical at large $J_2/\Delta$.
Here we explain this behavior in the strong-coupling
limit.

Consider Eq.~\eqref{eq:model} at $h_z=0$ with both
exchanges antiferromagnetic. An elementary triangle
formed by $J_n$ bonds, with $n=1,2$, has exchange
energy $-J_n/4$ when one spin is opposite to the other
two and $3J_n/4$ when all three spins are parallel.
For $n=2$, these triangles belong to the three enlarged
triangular lattices shown in Fig.~\ref{fig:2}(b).

Let $p_n$ denote the average probability that all three
spins on such a triangle are parallel in the $S^z$ basis.
For a lattice of $N$ sites, there are $2N$ elementary
triangles of each type, with each bond shared by two
triangles. The energy per site is therefore
\begin{equation}
    e=-\frac{J_1+J_2}{4}
    +J_1p_1+J_2p_2+\Delta m_y,
\end{equation}
where $e=\langle\mathcal H\rangle/N$ and
$m_y=N^{-1}\sum_i\langle S_i^y\rangle$.

The classical stripe state has $p_1=p_2=0$ and thus
minimizes both exchange energies simultaneously,
\begin{equation}
    e_{\mathrm{stripe}}^{(0)}
    =-\frac{J_1+J_2}{4}.
\end{equation}
Each spin has four antiparallel and two parallel
neighbors of either kind. Flipping a single spin
therefore costs $J_1+J_2$, so the transverse field
does not lower the stripe energy to first order.

Consider first $J_1\gg J_2,\Delta$.
To first order in $J_2$ and $\Delta$, the ground-state
energy per site is obtained by minimizing $e$ over
normalized states in the degenerate manifold with
$p_1=0$. Within this manifold, the energy relative
to the classical stripe state is
\begin{equation}
    \frac{e-e_{\mathrm{stripe}}^{(0)}}{\Delta}
    =\frac{J_2}{\Delta}p_2+m_y.
\end{equation}
While $J_2$ favors stripe order, a three-sublattice
state can gain energy to first order in $\Delta$.
Consider a trial state in which the spins on two
sublattices point along $+z$ and $-z$, respectively.
Each spin on the third sublattice has three nearest
neighbors of each sign and can align along $-y$
without changing the nearest-neighbor exchange energy.
This gives a transverse-field energy of $-\Delta/6$
per site. Since the minimization depends only on
$J_2/\Delta$, the phase boundary approaches a constant
$J_2/\Delta$ at large $J_1/\Delta$.

\begin{samepage}
For $J_2\gg J_1,\Delta$, the same argument applies
to each of the three enlarged triangular lattices.
To first order in $J_1$ and $\Delta$, we minimize
$e$ over normalized states with $p_2=0$, for which
\begin{equation}
    \frac{e-e_{\mathrm{stripe}}^{(0)}}{\Delta}
    =\frac{J_1}{\Delta}p_1+m_y.
\end{equation}
The transverse field favors 3SL order on each enlarged
lattice, while $J_1$ couples the three lattices and
favors stripe order. The phase boundary thus approaches
a constant $J_1/\Delta$, accounting for the nearly
vertical boundary in Fig.~\ref{fig:1}.

\end{samepage}

\clearpage
\bibliography{ref}

\end{document}